\documentclass[conference]{IEEEtran}
\IEEEoverridecommandlockouts

\usepackage{cite}
\usepackage{amsmath,amssymb,amsfonts}
\usepackage{graphicx}
\usepackage{textcomp}
\usepackage{comment}
\usepackage[caption=false,font=footnotesize]{subfig}
\usepackage{capt-of}
\usepackage{graphicx}
\usepackage{booktabs}
\usepackage[hidelinks]{hyperref}
\usepackage{url}
\usepackage{xcolor}
\def\BibTeX{{\rm B\kern-.05em{\sc i\kern-.025em b}\kern-.08em
    T\kern-.1667em\lower.7ex\hbox{E}\kern-.125emX}}

\newcommand{\Egrad}{\ensuremath{E_{\mathrm{grad}}}}
\newcommand{\Esol}{\ensuremath{E_{\mathrm{sol}}}}

\newcommand{\Ecoh}{\ensuremath{E_{\mathrm{coh}}}}
 
\begin{document}

\title{Beyond Magnitude: Interpretable Descriptors of Cybersickness-Related Visual Motion in VR}

\author{\IEEEauthorblockN{Mahfujur Rahman}
\IEEEauthorblockA{\textit{Department of Computer Science} \\
\textit{Texas State University}\\
San Marcos, Texas, USA \\
mahfujur@txstate.edu}
\and
\IEEEauthorblockN{Isayas Berhe Adhanom}
\IEEEauthorblockA{\textit{Department of Computer Science}} 
\textit{Texas State University}\\
San Marcos, Texas, USA \\
isayas@txstate.edu}


\IEEEaftertitletext{%
  \begin{minipage}{\textwidth}
    \centering
    \includegraphics[width=\textwidth]{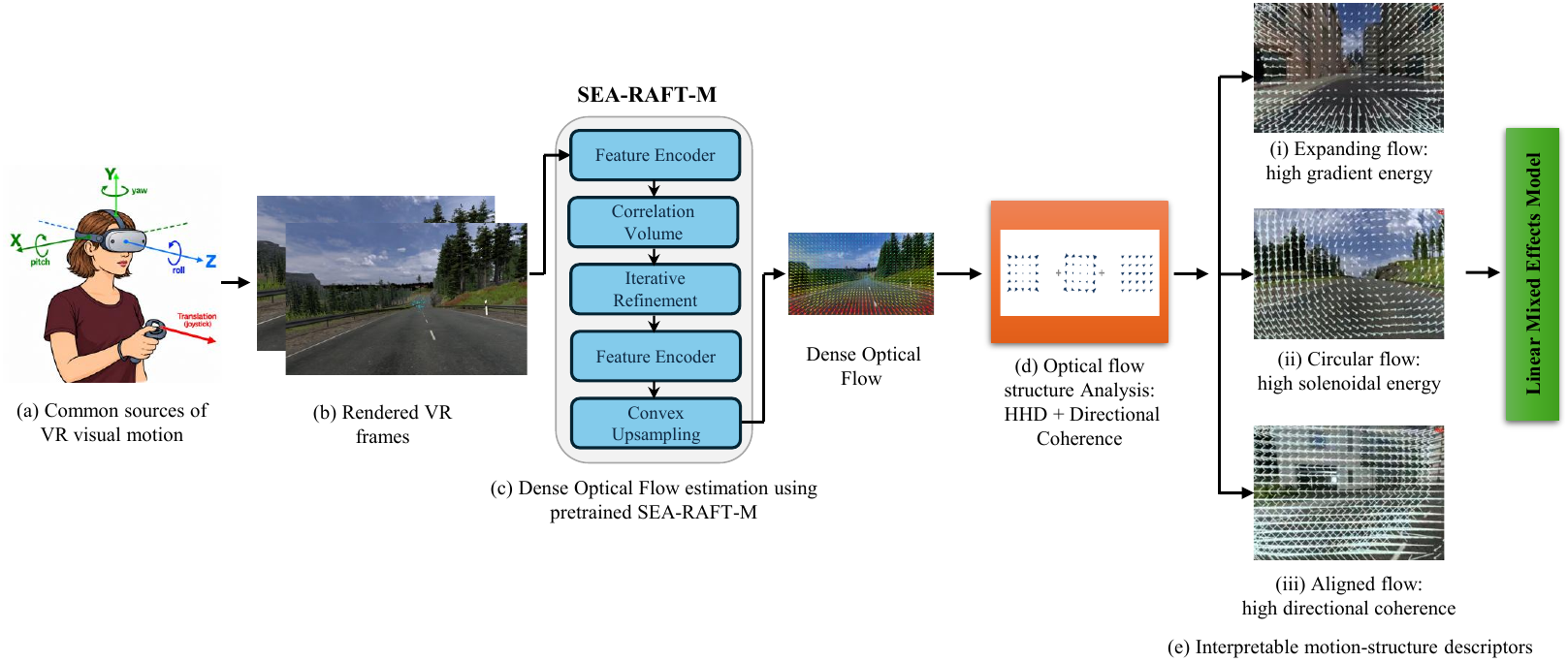}
    \captionof{figure}{Overview of the video-based analysis framework. In interactive VR,
user-initiated movements such as translation and rotation (yaw, pitch, roll) are reflected in the visual
motion of rendered frames, allowing motion structure to be analyzed from the
video itself. A pretrained SEA-RAFT-M model estimates dense optical flow
between consecutive frames. Helmholtz--Hodge decomposition and directional-coherence analysis then derive interpretable descriptors that respond to distinctive motion patterns, whose
associations with reported cybersickness discomfort are evaluated.}
    \label{fig:overview}
  \end{minipage}
  \vspace{0.5\baselineskip}%
}

\maketitle

{\small
\noindent
\copyright~2027 IEEE. Personal use of this material
is permitted. Permission from IEEE must be obtained
for all other uses, in any current or future media,
including reprinting/republishing this material for
advertising or promotional purposes, creating new
collective works, for resale or redistribution to
servers or lists, or reuse of any copyrighted
component of this work in other works.
\par}

\medskip

\begin{abstract}
Cybersickness remains a persistent barrier to virtual reality (VR).
Because it is driven largely by visual motion in the absence of corresponding vestibular
motion, identifying which properties of visual motion relate to discomfort is central to addressing it.
Existing computational approaches either offer limited interpretability about which motion structures drive discomfort, or rely on dataset-specific representations that may not transfer across applications. 
We introduce a physically interpretable framework based on Helmholtz--Hodge decomposition (HHD) of dense optical flow, complemented by a directional flow coherence descriptor, that characterizes translation- and rotation-related motion structure directly from rendered VR video without head
tracking, pose data, or added instrumentation.
Dense optical flow for these analyses was estimated using a pretrained SEA-RAFT-M neural model. 
Applying the framework to continuous VR navigation from 17 participants with linear mixed-effects models, we find that magnitude energy and all three structure descriptors are positively associated with discomfort both separately and after adjusting for time in VR. 
Jointly, the descriptors improve model fit beyond a time-plus-magnitude baseline: gradient energy showed the clearest unique association with discomfort, whereas solenoidal energy and directional coherence provided limited independent evidence after accounting for overlapping predictors and multiple comparisons. These findings suggest that the spatial organization of visual motion provides complementary information about cybersickness beyond overall motion magnitude.
\end{abstract}


\section{Introduction}
\label{sec:intro}

VR is now widely used across entertainment, training,
education, and healthcare, yet cybersickness, the discomfort many users feel
during immersion, remains a barrier to wider adoption of head-mounted
displays~\cite{Caserman_2021,Magaki2019a,Saredakis2020}. The most widely accepted
explanation is sensory conflict theory
\cite{Ng2018,oman:90,Stern1989}: discomfort can arise when visual
motion signals self-motion that the vestibular system does not corroborate.
Because optical flow is a primary visual cue for self-motion perception,
understanding which properties of visual motion are associated with
cybersickness is important for improving VR experiences. Recent
data-driven approaches analyze rendered VR video for
cybersickness estimation
\cite{du_learning_2023,Islam2021CybersicknessData, Jin2018, lee_motion_2019, Padmanaban2018}, 
but they often provide limited interpretability about which motion
characteristics drive discomfort.

In VR, self-motion typically combines two physically distinct
movement types: translational motion (linear forward locomotion)
and rotational motion (head turns and joystick-controlled rotation).
Both are perceived through coupled visual and vestibular signals;
yet the vestibular organs that register them are anatomically distinct: the otoliths sense linear acceleration while the semicircular
canals sense angular acceleration~\cite{Angelaki2008}. Crucially, each motion type
also produces a characteristic optical flow signature: translation
generates radial expansion from a focus of expansion, whereas
rotation produces a spatially coherent directional sweep~\cite{Warren1990, Matthis2022}.
These well-characterized properties of self-motion optics, rather
than environment-specific features, motivate our approach. Prior
work shows that translation and rotation provoke cybersickness at
different velocity and acceleration thresholds~\cite{Terenzi2020RotationalReality}, and that rotational and combined motions are especially provocative~\cite{bonato:09,Wibirama2020}, but
these studies present each motion type in isolation~\cite{Terenzi2020RotationalReality, So2001, bonato:09, Budhiraja2017RotationShooters, kemeny2017new, zhao_deep_2023}.
In continuous VR navigation, both co-occur continuously by user
choice and cannot be separated cleanly by experimental design. Identifying
which motion structures associate with discomfort, can therefore indicate which controllable design factors,
speed, turning mechanics, and navigation paradigm, deserve closer
attention.

Motivated by this, we introduce an interpretable
framework based on Helmholtz-Hodge
Decomposition~(HHD)~\cite{Bhatia2013, Guo2005}, which
decomposes optical flow into components with
distinct geometric properties. We derive two
motion structure descriptors from HHD: gradient
energy (\Egrad) characterizing expanding flow structures related to translation, and solenoidal energy (\Esol) characterizing
divergence-free circular structure associated with
head roll. Since head rotation (yaw, pitch) and
joystick-controlled turning produce directionally
coherent flow rather than circular patterns,
we complement HHD with a flow coherence descriptor (\Ecoh) targeting the
directional uniformity characteristic of those
rotational motions. All descriptors are computed directly from
rendered VR video and are grounded
in flow field physics rather than learned
parameters. It gives them a stable physical interpretation that can be evaluated across datasets
and consumer focused VR applications. Our framework is summarized in
Fig.~\ref{fig:overview}. A pretrained SEA-RAFT-M neural model
\cite{wang2024searaft} estimates the dense optical flow between consecutive
rendered frames for our purpose. 

We apply this framework to
first-person VR video from a previously
conducted user study, examining
associations between motion structure descriptors
and cybersickness discomfort using linear
mixed-effects models. Overall, our contributions are threefold: (1) we introduce
a \textbf{physically interpretable
motion analysis framework} that characterizes
translation- and rotation-related visual-motion structures
directly from rendered VR video, with
descriptor definitions independent of learned
dataset-specific parameters; (2) we show that these descriptors
\textbf{exhibit differentiated relationships with discomfort}
in continuous VR navigation: gradient energy showed the clearest
positive association across the main analyses, solenoidal energy showed
a clear individual association but substantial overlap with the other
energy-related measures, and directional coherence showed a smaller,
consistently positive association; and (3)
we provide \textbf{evidence from continuous VR navigation} indicating that
motion-structure descriptors collectively provide discomfort-related
information beyond magnitude.

Together, these contributions move beyond estimating
\emph{that} VR content may be uncomfortable toward
explaining \emph{which} motion structures discomfort
is associated with.

\section{Related Work}
\label{sec:related}

\subsection{Cybersickness and Visual Motion}
\label{sec:rw-background}

Cybersickness refers to the discomfort users experience during or after immersion in virtual environments, commonly including nausea, dizziness, disorientation, eyestrain, and headache~\cite{Chang2020, kolasinski:95}. The most widely accepted explanation is sensory conflict theory, which holds that discomfort arises when visual signals indicating self-motion conflict with vestibular cues sensed by a physically stationary body~\cite{keshavarz2014visually, Ng2018, oman:90, ReasonJ1978}. Alternative accounts exist: the postural instability hypothesis attributes sickness to a loss of stable postural control~\cite{riccio1991ecological}, and rest-frame theory emphasizes the role of stable visual references~\cite{Fernandes2016, nie_peripheral_2025}. However, all of these accounts locate the visually induced component of the conflict in the optical flow presented to the user. This is the premise our work builds on: because the dominant theoretical accounts treat visually specified self-motion as a central component of conflict, the \emph{structure} of that motion is closely tied to discomfort, and is therefore worth characterizing in its own right.

Measuring cybersickness is itself a central methodological problem. The Simulator Sickness Questionnaire (SSQ)~\cite{kennedy:93} remains the standard post-exposure instrument, but it yields post-session summary scores and cannot track how symptoms evolve during a session. Continuous in-session ratings capture this temporal progression~\cite{Adhanom2022,Fernandes2016} and provide time-resolved outcomes for relating visual-motion characteristics to discomfort during exposure. Physiological measures can provide complementary information about users’ responses to VR but often require additional instrumentation and may be influenced by individual variability and other sources of physiological activity ~\cite{Gersak2020EffectSickness,Hakkinen2002PosturalUse,Gavgani2017ProfilingCybersickness,liu_measuring_2017, demirseren2026}. These limitations motivate \emph{content-driven} approaches that analyze cybersickness-relevant visual motion directly from the VR imagery itself, the perspective we take here.

\subsection{The Role of Motion Type in Cybersickness}
\label{sec:rw-motiontype}

Sensory-conflict accounts distinguish mismatches between visual and vestibular signals from conflicts within the vestibular system, including between semicircular-canal and otolith cues~\cite{oman:90, Bertolini2016}. Translational and rotational self-motion are registered by distinct vestibular organs: the otoliths and the semicircular canals~\cite{Angelaki2008, Cheng2018}. They also produce distinct optical flow signatures: radial expansion from a focus of expansion versus a spatially coherent directional sweep~\cite{Raudies2012,Warren1990}. The conflict a visual scene induces therefore depends not only on how much visual motion is present, but on which type of self-motion it specifies and which vestibular channel it contradicts. Controlled studies support this distinction: translation and rotation provoke cybersickness at different velocity and acceleration thresholds~\cite{Terenzi2020RotationalReality}, and rotational and combined motions have been found especially provocative~\cite{bonato:09,Wibirama2020}. Motion \emph{type}, not motion magnitude alone, is thus a primary determinant of discomfort.

This makes which motion structure dominates the visual input a practically consequential question. Mitigation strategies such as field-of-view restriction, rest frames, and locomotion redesign~\cite{adhanom2020,Alzayer:19,Fernandes2016,nie_peripheral_2025,
wu2022adaptive} all act by suppressing or restructuring specific components of visual motion, and their effectiveness depends on knowing which components are most strongly associated with discomfort. Neither a single motion-magnitude summary nor a black-box discomfort predictor can supply this guidance, because neither attributes discomfort to a physically meaningful motion structure. In continuous VR navigation, however, translational and rotational motion are not presented in isolation as they are in controlled studies~\cite{Terenzi2020RotationalReality, So2001, bonato:09, Budhiraja2017RotationShooters, kemeny2017new, zhao_deep_2023}; users continuously and freely interleave forward locomotion with head and controller rotation, so the two motion types co-occur and cannot be separated by experimental design. Characterizing how each relates to discomfort within naturally mixed motion therefore requires characterizing each motion structure from the optical flow itself.

\subsection{Computational Analysis of Visual-Motion Structure}
\label{sec:rw-computational}

The structure of optical flow encodes the type of self-motion being performed, a relationship firmly established in vision science and neuroscience~\cite{Matthis2022, Raudies2012, Warren1990, Warren1988}. Recovering the contribution of each motion type from naturally co-occurring flow, rather than from isolated stimuli, therefore reduces to a problem of \emph{decomposing} the flow field into physically meaningful components. Existing computational approaches to this problem fall into two families, each with a complementary limitation.
 
The first applies machine learning directly to optical flow or stereoscopic video to estimate discomfort~\cite{du_learning_2023, Islam2021CybersicknessData, Jin2018, kim_deep_2022, lee_motion_2019, Padmanaban2018, zhao_deep_2023}. These models can be accurate, but they treat flow as a high-dimensional input mapped to a discomfort score through learned weights: even when predictive, they cannot attribute discomfort to a specific, physically meaningful motion structure, and their learned representations are dataset-dependent, so the features that matter in one corpus need not transfer to another. This is a limitation shared by statistical descriptors such as PCA applied to flow features~\cite{rahman2026objective}. The second family uses differential operators such as divergence and curl to characterize flow geometry~\cite{Arnaud2006, Raudies2012, Wu2017}. These descriptors are physically interpretable and have been widely used to characterize flow geometry outside the VR domain. However, because they are local differential operators, they are sensitive to local variations in the flow field. Consequently, they provide local measurements of motion geometry rather than a globally consistent decomposition~\cite{Bhatia2013}.
 
Helmholtz-Hodge Decomposition (HHD)~\cite{Bhatia2013, Guo2005} resolves the tension between interpretability and global consistency. It separates any sufficiently smooth flow field, globally and exactly, into a gradient (irrotational) component that characterizes translation-dominated radial expanding structure and a solenoidal (divergence-free) component that characterizes swirling and circular patterns which may arise from head roll, with the separation determined by physics rather than by dataset statistics. Because HHD components retain the same physical interpretation across inputs,
the resulting descriptors are interpretable and dataset-independent, unlike data-dependent representations and potentially less stable pointwise measures. The solenoidal component alone, however, does not fully characterize rotational self-motion: as Warren and Hannon~\cite{Warren1990} showed, observer rotation can produce directionally aligned flow in central vision, so what distinguishes it is \emph{directional coherence} rather than divergence-free circular structure. The Mean Resultant Length of flow angles~\cite{Fisher1993} measures this uniformity, approaching one when vectors align and zero when they are broadly distributed, making it a useful complement to HHD for characterizing rotation-sensitive flow. We build our rotation-sensitive descriptor directional flow coherence on this basis.
 
In summary, no prior approach provides a physically
interpretable, dataset-independent characterization
of the translational and rotational motion structures
that co-occur in continuous VR navigation and
their associations with cybersickness discomfort.
This is the gap our framework addresses, and it
underlies our first research question.

\section{Methodology}
\label{sec:methodology}

This study is guided by two research questions:

\smallskip
\noindent\textbf{RQ1:}  How are the physically interpretable motion-structure descriptors (gradient energy, solenoidal energy, and directional flow coherence) associated with cybersickness in continuous VR navigation, and do these associations differ across descriptors?

\smallskip
\noindent\textbf{RQ2:} Do these motion-structure descriptors collectively provide discomfort-related information beyond magnitude energy, an overall measure of optical-flow amount?

\smallskip
We address both questions with a common analysis pipeline, detailed in the following sections. We first estimate dense optical flow from the rendered VR video (Section~\ref{sec:optical_flow}), then derive a small set of physically interpretable motion-structure descriptors from each flow field (Section~\ref{sec:descriptors}) and aggregate them over the interval preceding each discomfort rating (Section~\ref{sec:temporal_agg}). We then relate the descriptors to reported discomfort using linear mixed-effects models (Section~\ref{sec:statistical_analysis}).

\subsection{Optical Flow Computation}
\label{sec:optical_flow}

Reliable dense optical-flow estimation is important for our framework because
the subsequent descriptors characterize the structural organization of the
estimated optical flow field. We therefore used the pretrained SEA-RAFT-M neural
optical-flow model~\cite{wang2024searaft}. SEA-RAFT is a high-performing contemporary
optical-flow estimator that combines strong benchmark accuracy, computational
efficiency, and demonstrated cross-dataset generalization. Its recurrent
architecture encodes consecutive RGB frames, constructs a multiscale
correlation representation, predicts an initial flow field, and iteratively
refines that estimate through learned update blocks~\cite{wang2024searaft}. These properties make it
well suited to estimating dense and structurally detailed visual motion in
naturalistic VR video.

Given consecutive RGB frames $I_t$ and $I_{t+1}$, the model estimated the dense flow field
\begin{equation}
    \mathbf{F}_t(x,y)
    =
    \bigl(u_t(x,y),v_t(x,y)\bigr),
    \label{eq:flow_field}
\end{equation}
where $u_t$ and $v_t$ denote horizontal and vertical image displacement, respectively, in pixels per video frame. SEA-RAFT-M served as a fixed front end: all motion-structure descriptors were computed analytically from its flow fields.

\begin{figure*}[!t]
    \centering
    \includegraphics[width=0.8\textwidth]{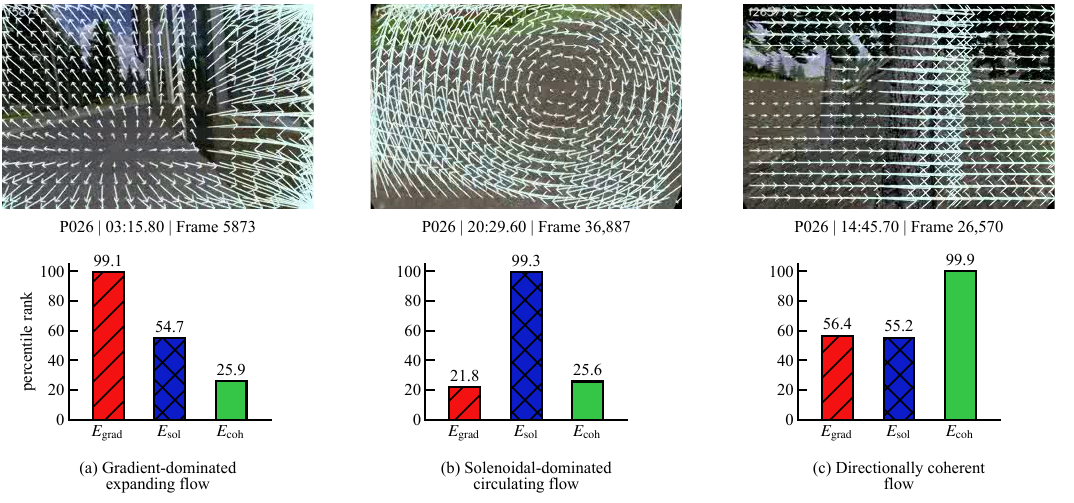}
    \caption{Representative dense optical-flow structures (a) gradient-dominated expanding flow, (b) solenoidal-dominated
    circular flow, and (c) directionally coherent flow. The bars below each
    frame show its percentile rank for gradient energy, solenoidal energy, and
    directional coherence relative to the global distribution of all usable
    frame-level values across participants. }
    \label{fig:motion_examples}
\end{figure*}

\subsection{Motion Structure Descriptors}
\label{sec:descriptors}
To address \textbf{RQ1}, we derive three complementary
motion structure descriptors from the optical flow
field for association with cybersickness discomfort,
as described below.

\subsubsection{Helmholtz-Hodge Decomposition}
\label{sec:hhd}

We decompose the optical flow field $\mathbf{F}$ into
gradient and solenoidal components, following the
FFT-based formulation of HHD described by Bhatia et
al.~\cite{Bhatia2013}. After excluding the spatial mean
(DC component), a sufficiently smooth vector field on a
periodic domain can be decomposed as:
\begin{equation}
  \mathbf{F} = \mathbf{F}_\text{grad} +
    \mathbf{F}_\text{sol}
  \label{eq:hhd}
\end{equation}
where $\mathbf{F}_\text{grad} = \nabla\phi$ is the
gradient (irrotational) component and
$\mathbf{F}_\text{sol} = \nabla \times \psi$ is the
solenoidal (divergence-free) component. We solve for the
scalar potential $\phi$ and stream function $\psi$ using
spectral Poisson equations in the frequency domain, with
the zero-frequency terms of $\phi$ and $\psi$ set to zero;
FFT frequencies assume unit pixel spacing. The components
are then recovered as per-pixel vector fields:
\begin{align}
  \mathbf{F}_\text{grad} &= \left(
    \frac{\partial \phi}{\partial x},
    \frac{\partial \phi}{\partial y}\right)
    \label{eq:fgrad} \\
  \mathbf{F}_\text{sol}  &= \left(
    \frac{\partial \psi}{\partial y},
    -\frac{\partial \psi}{\partial x}\right)
    \label{eq:fsol}
\end{align}
The vector fields $\mathbf{F}_\text{grad}$ and
$\mathbf{F}_\text{sol}$ are per-pixel 2D fields; we
summarize each as a scalar energy density over $N$
pixels to obtain a single per-frame value suitable
for statistical modeling:
\begin{align}
  E_\text{grad}(t) &= \frac{1}{N}
    \sum_{(x,y)} \|\mathbf{F}_\text{grad}(x,y,t)\|^2
    \label{eq:egrad} \\
  E_\text{sol}(t)  &= \frac{1}{N}
    \sum_{(x,y)} \|\mathbf{F}_\text{sol}(x,y,t)\|^2
    \label{eq:esol}
\end{align}

\Egrad{} characterizes the expansive radial optic-flow structure~\cite{Bhatia2013, Guo2005} associated with translational motion, whereas \Esol{} characterizes complementary swirling and circulating patterns~\cite{Guo2005, Bhatia2013} that may arise from head roll. These circular patterns differ, however, from the flow that head rotation (yaw,
pitch) and joystick turning produce: as Warren and Hannon~\cite{Warren1990} showed, observer rotation yields an approximately parallel, laminar sweep whose defining feature is \emph{directional uniformity}. This motivates a dedicated third descriptor, directional flow coherence (\Ecoh{}).

\subsubsection{Directional Flow Coherence}
\label{sec:ecoh}

To characterize the directional uniformity characteristic
of rotational optic flow, we compute flow coherence
using the Mean Resultant Length~(MRL)~\cite{Fisher1993},
a circular-statistical measure of angular
concentration that approaches 1 when flow vectors
share a common direction and 0 when they are broadly
distributed. Within each frame we restrict the MRL to \emph{active} pixels, those whose flow magnitude is at least the frame's 30th percentile, so that near-static background does not dominate the estimate: Given this, the directional flow coherence
descriptor \Ecoh:
\begin{align}
  E_\text{coh}(t) &= \left\| \frac{\sum_{k}
    e^{i\theta_k(t)}}{N_a} \right\| \label{eq:ecoh}
\end{align}
where $\theta_k(t) = \text{arctan2}(v_k, u_k)$ is the flow angle at active
pixel $k$, computed from the horizontal ($u_k$) and vertical ($v_k$)
components of the optical flow $\mathbf{F}_t$ at that pixel, and $N_a$ is the
number of active pixels.

As a baseline for overall motion amount, we also compute magnitude energy, 
$E_{\mathrm{mag}}$, which summarizes how much visual motion is present without regard to its spatial organization:

\begin{equation}
E_{\mathrm{mag}}(t)
=
\frac{1}{N}\sum_{(x,y)}
\left(u(x,y,t)^2+v(x,y,t)^2\right).
\label{eq:emag}
\end{equation}

\Egrad, \Esol, and \Ecoh{} are physically grounded proxies, not pure or exclusive
measurements of translational and rotational motion; together they operationalize distinct aspects of visual-motion structure that we relate to discomfort.

Figure~\ref{fig:motion_examples} illustrates the three descriptors on representative frames from the dataset (Section~\ref{sec:dataset}). For each descriptor we selected one frame whose value exceeded the 99th percentile of its distribution across all usable frames and overlaid the estimated flow.


\subsection{Temporal Aggregation}
\label{sec:temporal_agg}

Per-frame descriptor values are aggregated over the interval preceding each discomfort rating (Section~\ref{sec:dataset}), giving one value per rating interval.
For \Egrad{} and \Esol, which are continuous framewise energy measures through the interval, we use the interval mean. For \Ecoh, the mean is inadequate: head rotation (yaw, pitch) and controller-based turning are episodic, brief turns interspersed with sustained forward translation~\cite{Adhanom2022}, so averaging over frames in which high-coherence frames are rare collapses the rotational signal toward zero. We therefore summarize \Ecoh{} with an event count: the number of distinct high-coherence episodes, defined as contiguous runs with $\Ecoh \geq 0.55$ lasting at least 3 frames. We enter its rate (events per minute) as the coherence predictor. Magnitude energy, $E_{\mathrm{mag}}$, is aggregated in the same way as the energy descriptors, using the interval mean.

\section{Dataset}
\subsection{Overview}
\label{sec:dataset}

We use the dataset of Adhanom et al.~\cite{Adhanom2022}, a cybersickness study
of 19 participants (11 male, 8 female; mean age 22.8, SD 3.6), of whom 17 have
complete usable video and form our analysis sample. The dataset fits the
present study for three reasons. First, it captures continuous VR navigation in
a realistic environment, the condition in which translational and rotational
motion co-occur by user choice and cannot be experimentally disentangled.
Second, it records discomfort every minute during exposure, so each
visual-motion descriptor can be aligned with the roughly one-minute interval
preceding a rating. Third, participants were prescreened for cybersickness
susceptibility or minimal prior VR experience, which widened the range of
discomfort outcomes; two participants discontinued early due to severe
discomfort, adding the outcome variance that association-based modeling
requires.



\begin{figure}[t]
    \centering
    \includegraphics[width=0.98\linewidth]{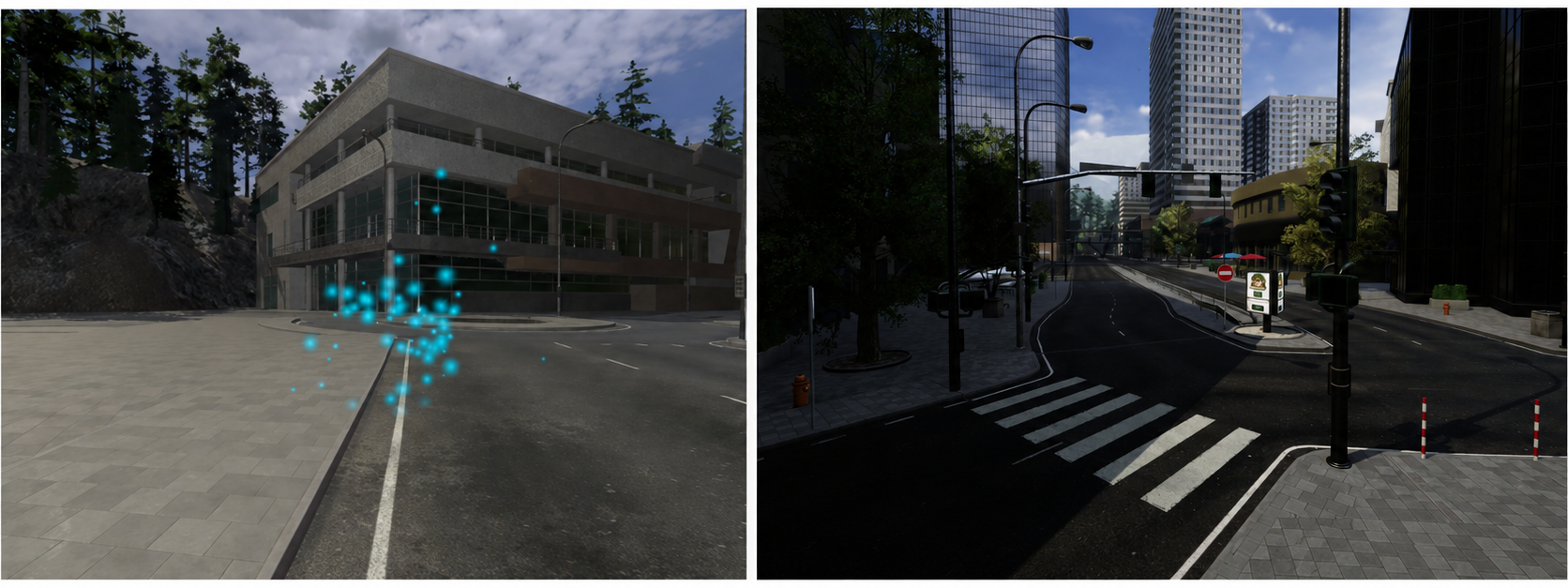}
    \caption{Representative first-person views from the realistic
Windridge City environment, showing varied scene geometry.}
    \label{fig:dataset_environment}
\end{figure}

Discomfort was rated every minute on a 0--10 discomfort score ~\cite{Fernandes2016, Adhanom2022}; the study additionally collected
SSQ~\cite{kennedy:93} measures. Sessions lasted up to 20 minutes,
with early termination allowed, and we use the continuous ratings as the
outcome variable. The original five-day protocol used a realistic and an
abstract environment; we analyze only Day~1 of the realistic environment, an
adaptation of Windridge City~\cite{UnityTechnologies2021WindridgeCity} with
dense cityscapes, forests, flower fields, and winding roads (Fig.~\ref{fig:dataset_environment}). Participants
performed a waypoint-guided navigation task, controlling translation with a
gamepad and rotation by head steering, so forward translation and head rotation
co-occurred continuously rather than in the isolated form used by controlled
stimuli. The original study was IRB-approved and this is a secondary analysis of de-identified data.

\subsection{Data Preprocessing}
Visual data were recorded with OBS (Open Broadcaster Software) and the OpenVR
Input Plugin, capturing the left-eye view of the HTC Vive Pro Eye (combined
resolution 2880$\times$1600) at 60~fps, synchronized via Lab Streaming Layer
(LSL)~\cite{Kothe2025} timestamps. Frames were downsampled to $320\times210$
pixels and 30~fps to reduce computational cost, and optical flow was computed
between consecutive frames. Using the synchronized timestamps, each discomfort
rating was paired with the optical-flow frames recorded since the preceding
rating; the first interval spanned session start to the first rating. Motion
descriptors were computed within each interval and paired with the discomfort
score reported at its end. In total, 332 rating intervals from the 17 participants were available for analysis.

\section{Statistical Analysis and Results}
\label{sec:results}

\subsection{Statistical Analysis}
\label{sec:statistical_analysis}

We examine associations between motion structure
descriptors and cybersickness discomfort using linear
mixed-effects models~\cite{bates2015fitting},
accounting for repeated measurements and
participant-specific baseline differences with a
random intercept for participant. Discomfort Score
(0--10 continuous) is the outcome. All motion descriptors were z-standardized across the pooled analysis intervals before model
fitting. For \textbf{RQ1}, the model uses one
motion descriptor as a fixed effect. Magnitude energy,
$E_{\mathrm{mag}}$, was fitted alone as the motion-amount baseline, and each
motion-structure descriptor was fitted separately:
\begin{equation}
    \mathrm{Discomfort}\sim X+(1\mid\mathrm{Participant}),
    \label{eq:individual_lmm}
\end{equation}
where
$X\in\{E_{\mathrm{mag}},E_{\mathrm{grad}},E_{\mathrm{sol}},E_{\mathrm{coh}}\}$.
These models estimated each descriptor's overall association with discomfort
when modeled separately.
Cybersickness severity is known to increase
with time spent in VR independent of motion
content~\cite{stanney_identifying_2020, laviola:00}. To account for overall
session progression, we then fitted a time-adjusted
model for magnitude energy and each descriptor:
\begin{equation}
    \mathrm{Discomfort}\sim
    \mathrm{Time}+X+(1\mid\mathrm{Participant}).
    \label{eq:time_adjusted_lmm}
\end{equation}
For each descriptor, a likelihood-ratio test compared its time-adjusted model
with a time-only model to assess whether the descriptor provided additional
explanatory information beyond time. For \textbf{RQ2}, we tested whether the
descriptors jointly provided information beyond a baseline containing time and
magnitude energy and assessed their unique associations:
\begin{multline}
    \mathrm{Discomfort}\sim \mathrm{Time}+E_{\mathrm{mag}}
    +E_{\mathrm{grad}}+E_{\mathrm{sol}}\\
    +E_{\mathrm{coh}}+(1\mid\mathrm{Participant}).
    \label{eq:joint_lmm}
\end{multline}
An omnibus likelihood-ratio test~\cite{bates2015fitting, Luke2016} compared the joint model with the
time-plus-magnitude-energy baseline. Three drop-one likelihood-ratio tests then removed each motion-structure
descriptor in turn to assess its unique contribution in the joint model.
Predictor overlap was examined using pairwise Pearson correlations and
variance inflation factors (VIFs).

Models used to report fixed-effect coefficients, 95\% confidence intervals,
Wald $p$-values, and marginal $R^2$ were fitted by restricted maximum
likelihood (REML). Models compared using likelihood-ratio tests were refitted by
maximum likelihood (ML), because REML likelihoods are not comparable
when the fixed-effect terms differ~\cite{bates2015fitting}.
Marginal $R^2$ quantified variance explained by the fixed effects. Benjamini--Hochberg false-discovery-rate (FDR) correction
~\cite{Benjamini1995} was applied separately to the three
descriptor-beyond-time likelihood-ratio tests and the three
drop-one likelihood-ratio tests. Wald tests were two-sided with $\alpha=.05$.

Robustness analyses included refitting the models using only the 15
participants who completed the full session ($n=300$ intervals).
Leave-one-participant-out (LOPO) analyses were also performed by excluding
each participant in turn. We also recomputed directional coherence events across alternative
thresholds. We also refitted the RQ2 models with participant-specific random
slopes for time. Primary LMMs used participant random intercepts; the
random-slope analysis was used as a longitudinal sensitivity check.

\begin{figure}[!t]
\centering
\includegraphics[width=\columnwidth]{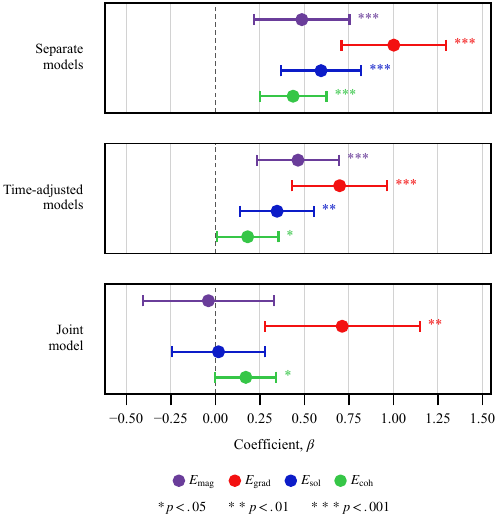}
\caption{LMM coefficients and 95\% confidence intervals for standardized
motion predictors in (top) separate, (middle) time-adjusted, and (bottom) joint
models.}
\label{fig:lmm_coefficients}
\end{figure}

Figure~\ref{fig:lmm_coefficients} visualizes the coefficients across the
separate, time-adjusted, and joint models, and
Table~\ref{tab:lmm_coefficients} reports their estimates.

\subsection{Results}
Because the motion descriptors were standardized while discomfort remained on
its original 0--10 scale, each $\beta$ represents the change in discomfort
points associated with a one-standard-deviation increase in the corresponding
motion measure. 
\subsubsection{Individual Associations with Discomfort}
\label{sec:results_individual}

Magnitude energy was positively associated with discomfort when
fitted alone ($\beta=0.486$, 95\% CI $[0.218,0.754]$, $p<.001$,
$R^2_{\mathrm{m}}=.054$), confirming that overall motion energy contained
discomfort-related information. Addressing \textbf{RQ1}, all three
motion-structure descriptors were also positively associated with discomfort
in separate models. Gradient energy showed the largest coefficient and
fixed-effect variance contribution ($\beta=1.003$, 95\% CI
$[0.709,1.296]$, $p<.001$, $R^2_{\mathrm{m}}=.202$), followed by solenoidal
energy ($\beta=0.594$, 95\% CI $[0.367,0.820]$, $p<.001$,
$R^2_{\mathrm{m}}=.085$) and directional coherence ($\beta=0.437$, 95\% CI
$[0.249,0.624]$, $p<.001$, $R^2_{\mathrm{m}}=.044$). 

\begin{table}[!t]
\caption{LMM coefficients for standardized motion predictors across
three model specifications.}
\label{tab:lmm_coefficients}
\centering
\footnotesize
\setlength{\tabcolsep}{2.5pt}
\renewcommand{\arraystretch}{1.05}
\begin{tabular}{lrrrr}
\hline
Predictor & $\beta$ & 95\% CI & $p$ & $R^2_{\mathrm{m}}$ \\
\hline

\multicolumn{5}{l}{\textit{Separate models}} \\
Magnitude energy
    & 0.486 & $[0.218,\,0.754]$ & $<.001$ & .054 \\
Gradient energy
    & 1.003 & $[0.709,\,1.296]$ & $<.001$ & .202 \\
Solenoidal energy
    & 0.594 & $[0.367,\,0.820]$ & $<.001$ & .085 \\
Directional coherence
    & 0.437 & $[0.249,\,0.624]$ & $<.001$ & .044 \\
\hline

\multicolumn{5}{l}{\textit{Time-adjusted models}} \\
Magnitude energy
    & 0.464 & $[0.233,\,0.696]$ & $<.001$ & .138 \\
Gradient energy
    & 0.698 & $[0.430,\,0.966]$ & $<.001$ & .195 \\
Solenoidal energy
    & 0.347 & $[0.140,\,0.553]$ & $.001$ & .124 \\
Directional coherence
    & 0.181 & $[0.008,\,0.355]$ & $.040$ & .102 \\
\hline

\multicolumn{5}{l}{\textit{Joint model}} \\
Magnitude energy
    & $-0.039$ & $[-0.408,\,0.330]$ & $.837$ & .211 \\
Gradient energy
    & 0.713 & $[0.277,\,1.149]$ & $.001$ & .211 \\
Solenoidal energy
    & 0.018 & $[-0.243,\,0.279]$ & $.893$ & .211 \\
Directional coherence
    & 0.171 & $[0.00004,\,0.343]$ & $.0499$ & .211 \\
\hline
\end{tabular}
\end{table}

\subsubsection{Adjustment for Time in VR}
\label{sec:results_time}

After adjustment for time in VR, magnitude energy remained positively
associated with discomfort ($\beta=0.464$, 95\% CI $[0.233,0.696]$,
$p<.001$, $R^2_{\mathrm{m}}=.138$). Positive associations also remained for
gradient energy ($\beta=0.698$, 95\% CI $[0.430,0.966]$, $p<.001$,
$R^2_{\mathrm{m}}=.195$), solenoidal energy ($\beta=0.347$, 95\% CI
$[0.140,0.553]$, $p=.001$, $R^2_{\mathrm{m}}=.124$), and directional
coherence ($\beta=0.181$, 95\% CI $[0.008,0.355]$, $p=.040$,
$R^2_{\mathrm{m}}=.102$).

FDR-corrected likelihood-ratio tests similarly showed improvement over the
time-only model for gradient energy, $\chi^2(1)=25.40$
($p_{\mathrm{FDR}}<.001$); solenoidal energy, $\chi^2(1)=10.81$
($p_{\mathrm{FDR}}=.002$); and directional coherence,
$\chi^2(1)=4.23$ ($p_{\mathrm{FDR}}=.040$). Thus, each descriptor provided explanatory information about discomfort
beyond time in VR.

\subsubsection{Motion Structure Beyond Magnitude Energy}
\label{sec:results_joint}

Addressing \textbf{RQ2}, adding the three motion-structure descriptors to the
time-plus-magnitude-energy baseline improved model fit
($\chi^2(3)=14.26$, $p=.003$), with the joint model achieving
$R^2_{\mathrm{m}}=.211$ (Table~\ref{tab:model_comparisons}). Thus, even
after accounting for overall motion energy and time in VR, information about
how visual motion was structurally organized remained relevant.

Within the joint model, gradient energy retained a positive association
($\beta=0.713$, 95\% CI $[0.277,1.149]$, $p=.001$), and its drop-one test
remained significant after correction ($\chi^2(1)=10.32$,
$p_{\mathrm{FDR}}=.004$). Solenoidal energy showed no distinguishable unique
association ($\beta=0.018$, 95\% CI $[-0.243,0.279]$, $p=.893$;
$p_{\mathrm{FDR}}=.884$). Directional coherence retained a small positive coefficient
($\beta=0.171$, 95\% CI $[0.00004,0.343]$, $p=.0499$), although its
unique contribution was not significant after FDR correction
($p_{\mathrm{FDR}}=.074$). Magnitude energy also showed
no significant conditional association in the joint model
($\beta=-0.039$, 95\% CI $[-0.408,0.330]$, $p=.837$).

Overall, the descriptor set improved model fit beyond magnitude energy, with
gradient energy providing the clearest unique contribution.

\begin{table}[!t]
\caption{Likelihood-ratio tests for descriptor contributions.
FDR correction was applied within each three-test family.}
\label{tab:model_comparisons}
\centering
\footnotesize
\setlength{\tabcolsep}{3pt}
\renewcommand{\arraystretch}{1.05}
\begin{tabular}{lrrr}
\hline
Comparison & $\chi^2(df)$ & $p$ & $p_{\mathrm{FDR}}$ \\
\hline

\multicolumn{4}{l}{\textit{Descriptor beyond time}} \\
Gradient energy
    & 25.40 (1) & $<.001$ & $<.001$ \\
Solenoidal energy
    & 10.81 (1) & $.001$ & $.002$ \\
Directional coherence
    & 4.23 (1) & $.040$ & $.040$ \\
\hline

\multicolumn{4}{l}{\textit{Descriptor set beyond time and magnitude energy}} \\
Omnibus descriptor set
    & 14.26 (3) & $.003$ & --- \\
\hline

\multicolumn{4}{l}{\textit{Unique descriptor in joint model}} \\
Gradient energy
    & 10.32 (1) & $.001$ & $.004$ \\
Solenoidal energy
    & 0.02 (1) & $.884$ & $.884$ \\
Directional coherence
    & 3.86 (1) & $.049$ & $.074$ \\
\hline
\end{tabular}
\end{table}

\subsection{Predictor Overlap}
\label{sec:results_diagnostics}

Magnitude energy correlated strongly with gradient energy ($r=.817$) and
solenoidal energy ($r=.769$), and the two HHD energies were also correlated
($r=.743$). Directional-coherence event rate showed weaker correlations with
magnitude energy ($r=.393$), gradient energy ($r=.358$), and solenoidal energy
($r=.353$). The corresponding VIFs were 3.74 for magnitude energy, 3.34 for
gradient energy, 2.72 for solenoidal energy, and 1.19 for directional
coherence. The energy-related predictors therefore contained substantial
shared information, although all VIFs remained below 4. The joint coefficients
represent associations conditional on this overlap, explaining why the
separate and joint estimates differ.

\subsection{Robustness Analyses}
\label{sec:results_robustness}

For robustness analysis, restricting the analysis to the 15 participants who completed the full
session ($n=300$ intervals) preserved positive time-adjusted associations for
gradient energy ($\beta=0.474$, 95\% CI $[0.191,0.757]$, $p=.001$),
solenoidal energy ($\beta=0.250$, 95\% CI $[0.055,0.446]$, $p=.012$), and
directional coherence ($\beta=0.184$, 95\% CI $[0.029,0.340]$, $p=.020$).
LOPO analyses also remained positive: gradient energy was significant in all
17 refits ($\beta=0.524$--$0.830$), solenoidal energy in 16 of 17
($\beta=0.188$--$0.445$), and directional coherence in 12 of 17
($\beta=0.107$--$0.260$).

With participant-specific random slopes for time, the descriptor set
continued to improve fit beyond the time-plus-magnitude-energy baseline
($\chi^2(3)=8.59$, $p=.035$). In the time-adjusted directional-coherence
model, testing coherence thresholds of 0.50, 0.55, and 0.60 yielded
$\beta=0.126$ ($p=.135$), $\beta=0.181$ ($p=.040$), and
$\beta=0.228$ ($p=.008$), respectively.  The direction of the association
was therefore consistent across thresholds, although its statistical strength
varied. Together, these checks supported the time-adjusted descriptor
associations and the RQ2 improvement beyond magnitude energy.

\section{Discussion}
\label{sec}

Overall, the findings show that motion energy was associated with discomfort, but the
joint analysis showed that motion-structure descriptors provided additional
explanatory information beyond magnitude energy and time in VR. This
additional evidence was concentrated primarily in gradient energy, which
showed the clearest unique and robust association.

\subsection{RQ1: Motion Structure and Discomfort}

Consistent with prior controlled studies, our results show that different
types of visual motion are not equally related to
cybersickness~\cite{Terenzi2020RotationalReality, bonato:09, Phlmann2021}.
Those studies, however, examined motion types in isolation, using controlled
stimuli, and could not show how these structures contribute when they are
naturally mixed. Our framework extends this by quantifying motion structure
directly from rendered video of continuous, user-controlled navigation, where
translation and rotation co-occur. In this naturalistic setting, all three
descriptors showed positive separate and time-adjusted associations, but
gradient energy (expansion-dominated flow) showed the strongest and most
stable association with discomfort. This is notable because isolated-stimulus studies often found rotational motion especially provocative~\cite{bonato:09}. In naturalistic
navigation, however, rotation-related flow tends to be brief and episodic,
whereas expansion-dominated flow is sustained throughout forward locomotion,
so its cumulative exposure may show a clearer association with discomfort.
A second factor is the locomotion paradigm. Translation was virtually
controlled, whereas steering followed head orientation, so expansion flow
had no physical counterpart, while some rotational flow accompanied actual
head motion. As sickness increases with visual--vestibular
mismatch~\cite{Nrnberger2021}, this sustained and vestibularly unsupported
expansion flow may have carried more of the discomfort-related signal.

Solenoidal energy and directional coherence were nevertheless positively associated with
discomfort, indicating that the visual-motion field contains relevant
structure beyond expansion alone. Their weaker independent evidence also
shows that the descriptors differ in unique contribution. More broadly,
the framework provides fixed, physically interpretable characterizations of
visual motion directly from rendered VR video.

\subsection{RQ2: Information Beyond Magnitude Energy}

The omnibus comparison provides the primary answer to \textbf{RQ2}: adding
the motion-structure descriptors improved model fit beyond the
time-plus-magnitude-energy baseline. Thus, the amount of visual motion alone
did not capture all discomfort-related information; its structural
organization also carried information. This finding has implications for how cybersickness is characterized and mitigated. Prior work has commonly relied on magnitude-based measures:
navigation speed has been used to characterize sickness
severity~\cite{So2001}, motion-speed features have been used to predict
sickness~\cite{Padmanaban2018}, and adaptive field-of-view restriction has been driven by overall optical-flow amount~\cite{wu2022adaptive}.
Our results suggest that such measures capture only part of the
discomfort-related signal, and that both prediction and mitigation would
benefit from also accounting for how visual motion is structured.

This result should also not be interpreted as all descriptors contributing equally.
Magnitude, gradient, and solenoidal energies shared substantial information,
so the joint model asks whether structural organization remains informative
after overall motion energy and overlapping predictors are accounted for.
Gradient energy retained the clearest unique contribution, suggesting that
expansion-dominated structure carried the strongest residual association with
discomfort. Solenoidal energy showed little distinguishable unique
contribution, whereas directional coherence retained a smaller positive
association. Robustness analyses supported this overall interpretation across participant exclusions, alternative time trajectories, and nearby coherence thresholds.

\subsection{Practical Implications, Limitations and Future Work}

Our work introduced three interpretable, physically grounded motion structure descriptors, and showed that they carry discomfort-related information beyond motion magnitude, primarily through gradient energy. The work can be particularly useful for VR developers for two reasons. First, because the descriptors are fixed rather than learned parameters from a particular dataset, they provide a common, interpretable measure for comparing the discomfort related motion structures of different levels, routes, or locomotion settings. Second, because the descriptors need only rendered video frames, recorded playthroughs can be screened for large expansion-dominated segments before user testing, identifying candidates for redesign or targeted mitigation.

The framework enables interpretable analysis directly from rendered VR video, without requiring pose data as an input. That advantage also creates an important limitation: optical flow alone cannot determine whether a structure arose from physically congruent head motion, virtual locomotion, scene
geometry such as object distance, or their combination. Because locomotion was user-controlled,
discomfort may also have influenced subsequent movement behavior. Future work
should therefore compare the descriptors with synchronized head and locomotion
data and experimentally manipulate translational and rotational motion. The analysis used one dataset with 17 participants, one environment, and one
continuous-navigation paradigm. With repeated exposure,
residual symptoms and adaptation~\cite{nie2026} may change how the
descriptors relate to discomfort.
Replication across datasets is a key next step.

\section{Conclusion}
\label{sec:conclusion}

This work derived gradient energy, solenoidal energy, and directional
coherence from dense optical flow in rendered VR video. All three were
positively associated with discomfort in separate and time-adjusted models
and jointly improved model fit beyond time and magnitude energy. Gradient
energy provided the clearest unique and robust evidence, whereas solenoidal
energy and directional coherence provided weaker unique evidence after
accounting for the other motion descriptors. Together, these findings suggest that visual motion structure provides complementary information about cybersickness beyond overall motion energy and motivate broader validation across VR environments and controlled motion conditions.

\section*{Acknowledgment}
The authors acknowledge Texas State University for providing research funding through the Research Enhancement Program (REP).
The authors also acknowledge the Texas Advanced Computing Center (TACC) at The University of Texas at Austin for providing computational resources, through allocation from the Advanced Cyberinfrastructure Coordination Ecosystem: Services and Support (ACCESS) program, which is supported by U.S. National Science Foundation grants \#2138259, \#2138286, \#2138307, \#2137603, and \#2138296.

\bibliographystyle{IEEEtran}
\bibliography{references}

\end{document}